\documentclass{article}

\usepackage{PRIMEarxiv}

\usepackage[utf8]{inputenc} 
\usepackage[T1]{fontenc}    
\usepackage{hyperref}       
\usepackage{url}            
\usepackage{booktabs}       
\usepackage{amsfonts}       
\usepackage{nicefrac}       
\usepackage{microtype}      
\usepackage{lipsum}
\usepackage{fancyhdr}       
\usepackage{graphicx}       
\graphicspath{{media/}}     

\usepackage{cite}
\usepackage{amsmath,amssymb,amsfonts}
\usepackage{algorithmic}
\usepackage{graphicx}
\usepackage{textcomp}
\usepackage{xcolor}
  
\title{VeriChain-FL: Decentralized federated learning via verifiable computation and consensus
}

\author{
  Zhizhong Tan \\
  School of Computer Science and Engineering \\
  Macau University of Science and Technology \\
  Macau\\
  \texttt{zhizhongtan@163.com} \\
   \And
  Xingxing Yang \\
  Saiyu Technology (Beijing) Co., Ltd. \\
  Beijing\\
  \texttt{xingxingyang517@gmail.com} \\
     \And
  Jiaowen Xu \\
  Shenzhen Huarui Information Technology Co., Ltd.‌‌ \\
  Shenzhen\\
  \texttt{xujiaow@163.com} \\
     \And
  Min Hu* \\
  School of Artificial Intelligence and Big Data \\
  Sichuan University of Arts and Science \\
  Dazhou\\
  \texttt{mileyhu2026@163.com} \\
     \And
  Chengfu Yang* \\
  School of Artificial Intelligence and Big Data \\
  Sichuan University of Arts and Science \\
  Dazhou\\
  \texttt{chengfu\_yang@163.com} \\
}

\begin{document}
\maketitle

\begin{abstract}
Current decentralized federated learning faces two unresolved challenges: consensus mechanisms and privacy preservation remain decoupled, with aggregation correctness relying on behavioral trust in coordinator nodes; cross-domain collaboration lacks a decentralized verification framework, making it difficult to form an auditable collaboration loop under data sovereignty constraints. To this end, this paper proposes VeriChain-FL, which deeply integrates Byzantine fault-tolerant consensus with verifiable secret sharing, transforming the verification of aggregation correctness from "node-trusted" to "collectively provable," thereby eliminating reliance on a central coordinator at the architectural level. A hierarchical cross-domain architecture comprising intra-domain attestation and inter-domain secondary consensus is further constructed, complemented by threshold encryption and aggregate signatures, enabling secure collaboration without relying on a trusted cross-domain third party. The on-chain contribution metric exhibits strong consistency with the Shapley value-theoretic optimum, forming a verifiable training–validation–incentive closed loop. Experimental results demonstrate that the proposed method achieves 76.89\% accuracy on CIFAR-10 under non-IID settings, only 1.36 percentage points below the SCAFFOLD baseline. Under 10\% malicious node attacks, performance degradation remains below 0.4 percentage points. Against gradient inversion attacks, the structural similarity index stays below 0.035, and the shard recovery success rate falls below 12\%. The system's communication, computation, and on-chain overheads all remain within practically acceptable bounds. Against the backdrop of increasingly stringent global data sovereignty regulations, this approach provides a decentralized, auditable, and incentive-compatible pathway for cross-domain federated collaboration, significantly extending the applicability of federated learning in sensitive data scenarios.
\end{abstract}


\section{Introduction}
In recent years, federated learning (FL) has attracted considerable attention from both academia and industry by aggregating local model updates from clients rather than raw data, thereby mitigating the data silo issue to some extent while providing a basic level of privacy protection \cite{mcmahan2017communication}. However, as FL transitions from theoretical investigation to large-scale cross-institutional and cross-geographical deployment, its canonical centralized architecture—which relies on a single parameter server for model coordination and aggregation—exhibits several inherent deficiencies that critically undermine its trustworthiness and usability in open, multi-stakeholder environments.

The centralized coordination paradigm of conventional FL tends to induce systemic fragility and trust bottlenecks. First, single-point-of-failure and trust dependence: once the central server is compromised by cyberattacks or internally manipulated, the entire training process either stalls or produces biased models. At the same time, participating parties lack effective means for verification and accountability \cite{li2021survey,chai2024survey,wen2023survey}. Second, absence of economic incentives: data holders are not adequately compensated for contributing local computational and communication resources, and rational participants lack sustained motivation for long-term engagement, thereby constraining model quality improvement \cite{tu2022incentive}. Third, privacy leakage risks: prior studies have demonstrated that adversaries can invert shared gradients to recover participants' raw data or infer membership information, posing severe threats to sensitive domains such as finance and healthcare \cite{jiang2024data,liu2024vertical}. Fourth, cross-domain compliance challenges: in collaborative scenarios involving multiple jurisdictions, a centralized server struggles to simultaneously satisfy divergent data localization requirements across regions \cite{kairouz2021advances,zhang2022challenges}. The common root of the above issues lies in the concentration of system security, correctness, and fairness in a single central node that resides outside the trust domains of all participating parties.

To address the aforementioned challenges, blockchain technology has attracted extensive attention due to its decentralization, immutability, and transparent traceability \cite{zhu2023blockchain,ma2020survey}. However, most existing works that integrate blockchain with federated learning remain confined to three superficial directions: employing blockchain as an immutable audit log \cite{zhang2025zkfhed}, utilizing smart contracts to automate task publication and result recording \cite{qu2022blockchain}, and replacing the single server with a preselected committee for aggregation \cite{zhou2024trustbcfl}. These solutions fail to fundamentally reconstruct the trust model—the correctness of the aggregation process lacks cryptographic enforcement, gradients may still be exposed to aggregation nodes in plaintext or weakly encrypted form, and the designs for incentive mechanisms and cross-domain collaboration largely remain at a conceptual level.

To address the above pain points, this paper proposes a multi-layered decentralized federated learning collaboration approach, termed VeriChain-FL. In contrast to existing schemes, the core objective of this work is to achieve \textit{trust delegation} and \textit{architectural decoupling} by distributing the four primary functions undertaken by the traditional central server—coordination, aggregation, verification, and incentive—down to the client layer, the coordinator network layer, and the blockchain layer for collaborative execution. Specifically, verifiable secret sharing and Pedersen commitments ensure the confidentiality of client gradients and the verifiability of individual shares: no coordinator can reconstruct the complete gradient, yet each can verify the correctness of the share it holds. A Byzantine fault-tolerant consensus protocol enables multiple coordinators to cross-validate the aggregation result, such that any proposal inconsistent with the reconstruction by the honest majority cannot garner sufficient votes. A two-tier consensus architecture—comprising intra-domain aggregation and inter-domain secondary consensus—facilitates secure cross-domain collaboration while satisfying data sovereignty constraints. An on-chain contribution evaluation and incentive mechanism quantifies participants' data volume and update direction into verifiable contribution scores, with rewards automatically allocated via smart contracts. The main contributions of this paper are summarized as follows.

\begin{itemize}
    \item \textit{Architecturally:} We introduce the design principles of trust delegation and functional decoupling. Through a three-phase process of share distribution, local aggregation, and BFT consensus, gradient confidentiality guarantees and aggregation correctness verification are unified within the same trust model, eliminating the need for a trusted central node.
    \item  \textit{Algorithmically:} We design a lightweight verifiable aggregation protocol with verification overhead $O(d \cdot k)$, which is lower than that of zero-knowledge proof-based schemes. The contribution metric adopts data volume and cosine similarity to approximate the Shapley value, with rewards automatically allocated, forming a training–validation–incentive closed loop.
    \item \textit{systematically‌:} We construct a hierarchical cross-domain architecture comprising intra-domain aggregation and inter-domain secondary BFT consensus, complemented by threshold encryption and Boneh–Lynn–Shacham (BLS) aggregate signatures to secure communication, thereby eliminating reliance on a trusted cross-domain coordinator.
\end{itemize}

The remainder of this paper is organized as follows. Section II reviews and discusses related work. Section III elaborates on the system design and core modules of VeriChain-FL. Section IV presents the experimental setup, results, and analysis. Section V concludes the paper and outlines future research directions.

\section{Related Work}

To overcome the inherent deficiencies of the centralized architecture in traditional federated learning, researchers have conducted extensive explorations along three dimensions: decentralized architectures, privacy-preserving and verifiable aggregation, and cross-domain collaboration with incentive mechanisms. This section systematically reviews related progress and clarifies the fundamental methodological distinctions between VeriChain-FL and existing works.

\subsection{Decentralized Federated Learning Architectures}

Eliminating the single trust root of the central server represents a core direction in the evolution of federated learning architectures. Early efforts primarily employed blockchain as an immutable logging system to enhance the auditability of the training process, yet they failed to alter the centralized nature of the aggregation phase \cite{zhang2025zkfhed,qu2022blockchain,zhou2024trustbcfl}. To replace the single aggregator, committee-based decentralized mechanisms have been proposed, in which a subset of nodes is selected via random sampling or reputation scores in each round to undertake gradient collection and aggregation \cite{che2022decentralized}. However, the security of such schemes remains heavily contingent on the honesty assumption of committee members, lacking cryptographic enforcement of aggregation correctness; malicious committee members can collude to output incorrect aggregated gradients without being readily detected.

Another line of work attempts to leverage BFT consensus protocols to construct a decentralized coordination layer \cite{li2020blockchain,kang2019toward}. While these approaches tolerate certain malicious behaviors by having multiple nodes reach consensus on model updates, they typically assume that gradients are transmitted in plaintext among nodes or lack verifiable packaging of gradient integrity and provenance before aggregation, thereby decoupling privacy preservation from the consensus process.

\subsection{Privacy Preservation and Verifiable Aggregation}

In the realm of privacy preservation, secure aggregation protocols leveraging secret sharing or secure multi-party computation represent one of the most mature technical pathways, as they prevent the aggregator from accessing individual plaintext gradients \cite{bonawitz2017practical,he2025towards}. However, classical secure aggregation protocols still rely on a centralized coordinator to initiate each round of aggregation and collect shares, thus failing to resolve the trust issue associated with the coordinator. Subsequent improvements have enhanced efficiency \cite{wu2025esafl,fu2026differentially,wei2023personalized,chen2024federated}, yet none have eliminated dependence on a central coordination role.

In the domain of verifiable aggregation, zero-knowledge proofs, particularly zk-SNARKs, have drawn considerable attention due to their succinct proofs and efficient verification; several works have explored their application to verifying the consistency between aggregation results and input gradients \cite{guo2020v,duan2024verifiable,wang2022vosa}. Nonetheless, zk-SNARKs incur substantial proof generation overhead—typically ranging from tens of seconds to several minutes—and most rely on trusted setups, rendering them difficult to deploy in large-scale federated learning scenarios with dynamically changing participants. More critically, these approaches generally treat privacy preservation and verifiability as two independent modules to be superimposed, resulting in excessive system complexity \cite{castro1999practical,yin2019hotstuff}.

\subsection{ Cross-Domain Federated Learning and Incentive Mechanisms}

With the strengthening of data sovereignty regulations, such as the GDPR and China's Data Security Law, cross-domain federated learning has emerged as a new research focus. The core challenge lies in enabling secure collaboration across distinct trust domains while satisfying the constraint that data does not leave its original domain \cite{zhang2025federated}. Most existing solutions advocate independent computation within each domain, with encrypted gradients exchanged through a semi-trusted coordination layer; however, this coordination layer itself becomes a new trust bottleneck and attack target. Some works have introduced cross-chain technology \cite{cheng2026furion} or conditional payment protocols \cite{zeng2025decentralized} in an attempt to decentralize inter-domain interactions, yet effective designs for verifying the correctness of cross-domain aggregation results remain lacking.

In terms of incentive mechanisms, existing token-based economic models predominantly allocate rewards according to participants' data volume or model accuracy \cite{wang2023incentive,zhan2021survey}, but two common issues persist: first, the contribution metric is decoupled from the training process and fails to effectively capture the genuine gain of the update direction to the global model; second, incentive distribution lacks integration with the verifiable aggregation mechanism, allowing malicious participants to obtain undeserved rewards through fabricated data or low-quality updates.

In summary, existing research still suffers from the following deficiencies: (1) trust assumptions are not fully eliminated, as most schemes rely on specific trusted nodes or off-chain coordinators; (2) cryptographic overhead remains prohibitive, with zk-SNARKs or fully homomorphic encryption facing performance bottlenecks; (3) incentives are decoupled from verifiability, with contribution evaluation separated from training validation; (4) cross-domain collaboration lacks decentralized design and largely remains at a conceptual stage. VeriChain-FL addresses these limitations by employing a lightweight technology stack combining VSS, BFT consensus, and smart contracts to achieve verifiable decentralized aggregation, embedding contribution evaluation into on-chain verification to form a training–validation–incentive closed loop, and transferring the trust basis for cross-domain collaboration to a distributed network via a two-tier consensus architecture.

\section{Methodology}

\begin{figure*}[!htp]
    \centering
\includegraphics[width=0.98\textwidth]{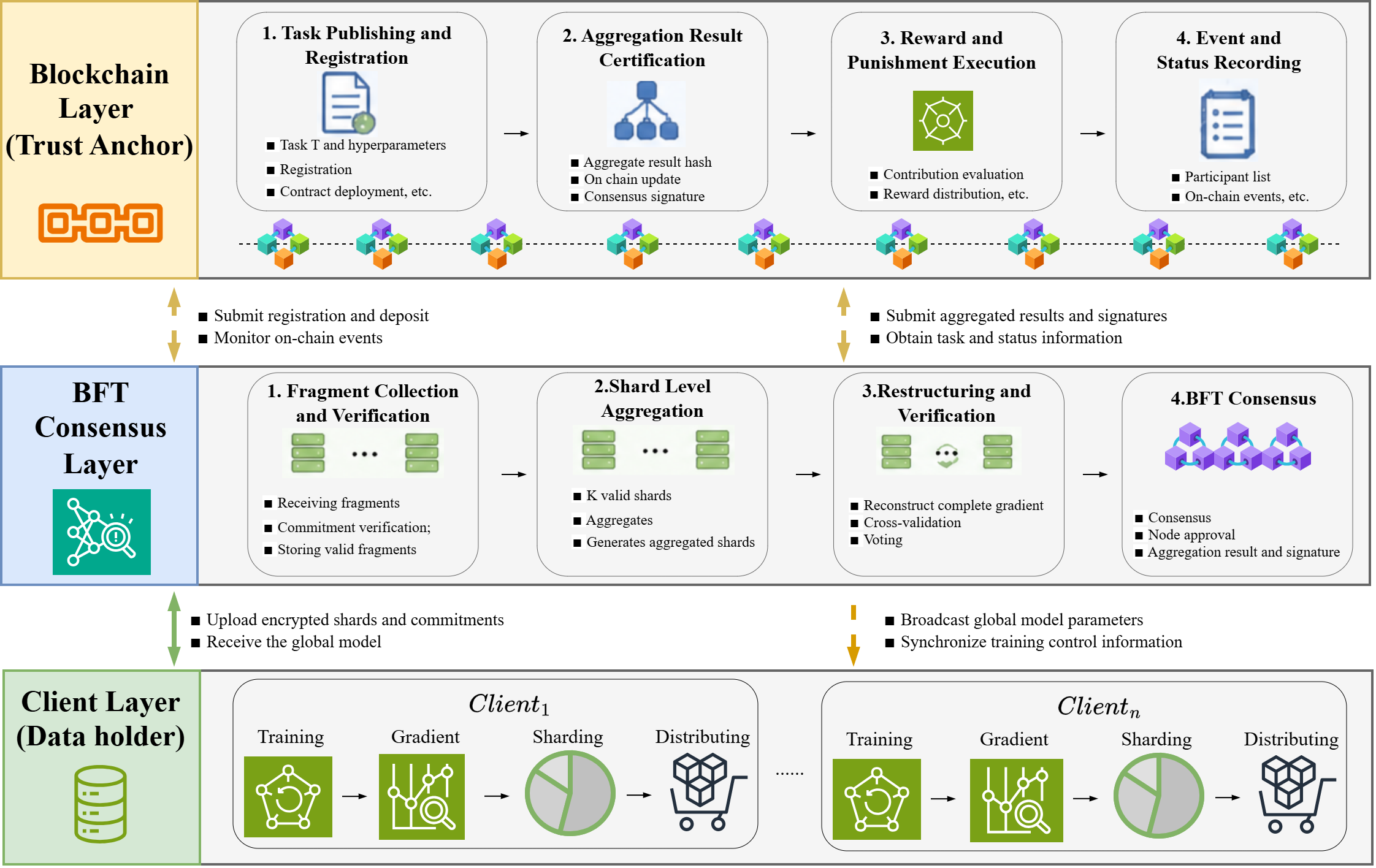}
    \caption{The architecture of the proposed VeriChain-FL.}
    \label{fig:modelframwork}
    \vspace{-1.0em}
\end{figure*}

To address the architectural dependence of traditional federated learning on a centralized parameter server, this paper proposes VeriChain-FL. The approach adheres to two core design principles: \textit{trust delegation} and \textit{functional decoupling}. The former distributes the four key functions originally undertaken by the central server—model coordination, gradient aggregation, result verification, and participation incentive—to multiple types of roles in the distributed network, each with distinct trust assumptions, for collaborative execution. The latter establishes mutual verification and checks-and-balances among modules through cryptographic protocols and consensus mechanisms, so that system security no longer depends on the honest behavior of any single participant. As illustrated in Fig. \ref{fig:modelframwork}, the system comprises three layers from bottom to top: the client layer performs local training and gradient share generation; the coordinator network layer consists of a set of consensus nodes responsible for share collection, threshold reconstruction, and Byzantine fault-tolerant verification; and the blockchain layer serves as a trust anchor, attesting only to task specifications, aggregation hashes, and incentive outcomes, without participating in any privacy-related computation.

\subsection{Task Publication and Registration}\label{section1}

The task publisher defines a structured tuple $\mathcal{T}$ for the training task and deploys it on the blockchain via a smart contract: $\mathcal{T}_{\text{params}} \triangleq \left\langle \mathcal{M}_{\text{arch}}, \mathcal{F}_{\text{agg}}, \mathcal{R}_{\text{rule}}, \Theta \right\rangle$, where $\mathcal{M}{\text{arch}}$ denotes the model architecture, whose SHA-256 hash $H_{M}$ serves as the globally unique model identifier; $\mathcal{F}_{\text{agg}}$ is the aggregation algorithm; $\mathcal{R}_{\text{rule}} = (N_{\text{min}}, N_{\text{max}}, k, \gamma, R_{\text{pool}}, \phi, \tau, \omega, \Delta T)$ comprises the task rules, in which $N_{\text{min}}$ and $N_{\text{max}}$ are the minimum and maximum numbers of participating clients, respectively, $k$ is the secret sharing reconstruction threshold, $\gamma$ is the client participation deposit (for penalizing malicious behavior), $R_{\text{pool}}$ is the total reward pool, $\phi$ is the contribution evaluation function (detailed in Section \ref{section4}), $\tau \in (0,1)$ is the gradient reconstruction difference tolerance threshold (default $\tau = 0.05$), $\omega$ is the threshold for consecutive client warnings (default $\omega = 3$), $\Delta T$ is the dispute submission window (default $\Delta T = 24$ block confirmations), and $\Theta$ is the set of training hyperparameters, including learning rate $\eta$, total communication rounds $T$, local training epochs $E$, and local batch size $B$.

Upon confirmation of the deployment transaction, the contract generates a global task identifier:
\begin{equation}\label{eq:1}
    \begin{aligned}
     \text{TaskID} = \text{SHA256}(\mathcal{T}_{\text{params}} \parallel \text{blockhash} \parallel \text{timestamp})
    \end{aligned}
\end{equation}
where $\parallel$ denotes byte-string concatenation, blockhash is the hash of the deployment block, and timestamp is the block timestamp. All subsequent interactions must carry this TaskID to ensure on-chain traceability.

A client $i$ participating in the task first computes statistics $\text{stats}_i = (n_i, \boldsymbol{\mu}_i, H_i)$ on its local dataset $\mathcal{D}_i$, where $n_i = |\mathcal{D}_i|$, $\boldsymbol{\mu}_i = \frac{1}{n_i} \sum_{(\mathbf{x}, y) \in \mathcal{D}_i} \mathbf{x}$ is the feature mean, and $H_i = -\sum_{c=1}^{C} p_c \log p_c$ is the label distribution entropy, with $p_c$ denoting the proportion of samples belonging to class $c$.

Let the task-predefined compliance constraint set be $\mathcal{C}{\text{cond}} = { c{\min}, c_{\text{ent}} }$, representing the minimum sample size threshold and the label distribution entropy threshold required for each client, respectively. Client $i$ checks whether all constraints are satisfied based on its local statistics $\text{stats}_i$ and generates a Boolean declaration vector $\text{decl}_i = (c_1(\text{stats}_i), c_2(\text{stats}_i))$. Subsequently, according to Equation (\ref{eq:1}), the client signs the declaration using its private key $\text{SK}_i$:
\begin{equation}\label{eq:2}
    \begin{aligned}
     \sigma_i = \text{Sign}_{\text{SK}_i}(\text{TaskID} \parallel \text{decl}_i \parallel \text{nonce})
    \end{aligned}
\end{equation}
where nonce is a random number for replay protection.

The client submits a registration transaction $\text{tx}_{\text{reg}} = (\text{PK}_i, \text{decl}_i, \sigma_i, \gamma)$ to the contract, where $\text{PK}_i$ is the client’s public key and $\gamma$ is the participation deposit. The contract verifies the signature and the compliance of the declaration, locks the deposit, and adds client $i$ to the participant list $\mathcal{P}_{\text{reg}}$. When the number of registered clients satisfies $|\mathcal{P}_{\text{reg}}| \geq N_{\text{min}}$, the coordinator nodes trigger the TaskReady event, and the task enters the ready state.

Assume the set of coordinator nodes is $\mathcal{C} = \{C_1, C_2, \ldots, C_m\}$, where $m = 3f + 1$ and $f$ is the maximum number of malicious nodes tolerated by the BFT protocol. To ensure the confidentiality and collusion resistance of aggregation result transmission in subsequent cross-domain communication, after the task enters the ready state, the coordinator nodes jointly execute a distributed key generation protocol to generate a threshold ElGamal key pair $(\text{PK}_{\text{th}}, \text{SK}_{\text{th}})$ satisfying. $\text{PK}_{\text{th}} = g^{\text{SK}_{\text{th}}} \in \mathbb{G}, \quad \text{SK}_{\text{th}} = \sum_{j \in \mathcal{S}} \lambda_{j,\mathcal{S}} \cdot \text{SK}_{\text{th}}^{(j)}, \\ \quad \forall \mathcal{S} \subseteq \mathcal{C}$, $|\mathcal{S}| = k$, where $\mathbb{G}$ is a cyclic group of prime order $p$, $g \in \mathbb{G}$ is a generator, $\text{SK}_{\text{th}}^{(j)}$ is the private key share held by node $C_j$, and $\lambda_{j,\mathcal{S}}$ is the Lagrange interpolation coefficient defined as
\begin{equation}\label{eq:3}
    \begin{aligned}
     \lambda_{j,\mathcal{S}} = \prod_{\ell \in \mathcal{S} \setminus {j}} \frac{-\xi_{\ell}}{\xi_j - \xi_{\ell}} \in \mathbb{Z}_p
    \end{aligned}
\end{equation}
with $\xi_j \in \mathbb{F}_p^*$ being the unique non-zero identifier of coordinator node $C_j$.

Each node submits its public key share $\text{PK}_{\text{th}}^{(j)} = g^{\text{SK}_{\text{th}}^{(j)}}$ along with the corresponding zero-knowledge proof $\Pi_{\text{DKG}}^{(j)}$ to the blockchain for independent verification by participants. Notably, this threshold key pair is employed solely for secure exchange of control messages and metadata among coordinator nodes, and does not involve encryption of gradient data, thereby decoupling the communication security layer from the aggregation security layer and simplifying security analysis.

To prevent malicious shares from interfering with the reconstruction process, a Pedersen commitment mechanism is introduced atop secret sharing, enabling coordinator nodes to verify the validity of each share upon collection; the detailed verification procedure is presented in Section \ref{section2}. With $m = 3f + 1$ and the threshold set to $k = 2f + 1$, any set containing $k$ valid shares necessarily comprises a majority of honest-node shares, thereby ensuring correct reconstruction even in the presence of up to $f$ colluding nodes.

\subsection{Local Training and Gradient Distribution}\label{section2}

At the beginning of each round $t$, the coordinator network reaches consensus via BFT on the current global model parameters $\mathbf{W}_t \in \mathbb{R}^d$, where $d$ denotes the number of model parameters. The leader node broadcasts $(\mathbf{W}_t, \sigma_{\mathbf{W}_t})$, with $\sigma_{\mathbf{W}_t} = \text{Sign}_{\text{SK}_{\text{leader}}}(H(\mathbf{W}_t) \parallel t \parallel \text{Root}_{t-1})$, where $\text{Root}_{t-1}$ is the state root of the on-chain Merkle tree, serving to prevent replay attacks. After each client verifies the signature validity and the model hash, it performs $E$ epochs of stochastic gradient descent training on its local data $\mathcal{D}_i$ using $\mathbf{W}_t$ as the initial parameters, yielding the gradient update:
\begin{equation}\label{eq:4}
    \begin{aligned}
     \Delta \mathbf{W}_i^{(t)} = \mathbf{W}_t^{(E)} - \mathbf{W}_t^{(0)} \in \mathbb{R}^d
    \end{aligned}
\end{equation}
where $\mathbf{W}_t^{(0)} = \mathbf{W}_t$ and $\mathbf{W}_t^{(E)}$ denotes the parameters after local training.

To reduce communication and computational overhead, the client applies Top-$K$ sparsification to $\Delta \mathbf{W}_i^{(t)}$, retaining the $K$ elements with the largest absolute values ($K \ll d$), resulting in the sparse representation $\Delta \widetilde{\mathbf{W}}_i^{(t)} \in \mathbb{R}^K$. The sparse gradient is then encoded into a finite field $\mathbb{F}_p$. Let the scaling factor be $S_f = 2^s$ (where $s$ is the preset precision in bits), and let the prime $p$ of the finite field satisfy $p > 2^s \cdot \max|\Delta \mathbf{W}_i^{(t)}|$ to prevent overflow. The encoding and decoding functions are respectively defined as:
\begin{equation}\label{eq:5}
    \begin{aligned}
     \text{Encode}(v) = \left\lfloor v \cdot S_f \right\rfloor \bmod p \in \mathbb{F}_p \\
     \text{Decode}(u) = \begin{cases}
    u / S_f, & 0 \leq u < (p-1)/2, \\
    (u - p) / S_f, & (p-1)/2 \leq u < p,
    \end{cases}
    \end{aligned}
\end{equation}
where $u \in \mathbb{F}_p$. After encoding, we obtain $\widetilde{\mathbf{W}}_i^{(t)} \in \mathbb{F}_p^K$.

The client employs Shamir secret sharing to split $\widetilde{\mathbf{W}}_i^{(t)}$ into $m$ shares with threshold $k = 2f + 1$. For each gradient component $v \in \mathbb{F}_p$, it constructs a polynomial of degree $k-1$: $f_{i,v}(z) = a_0 + a_1 z + a_2 z^2 + \cdots + a_{k-1} z^{k-1} \in \mathbb{F}_p[z]$, where $a_0 = v$ is the secret value and the remaining coefficients $a_1, \ldots, a_{k-1}$ are uniformly and randomly selected from $\mathbb{F}_p$. For coordinator node $C_j$ with unique identifier $\xi_j \in \mathbb{F}_p$ and $\xi_j \neq 0$, the client generates the share value $s_{i,j}^{(v)} = f_{i,v}(\xi_j)$, and combines all $K$ components into the vector share:
\begin{equation}\label{eq:6}
    \begin{aligned}
    \mathbf{s}_{i,j} = (s_{i,j}^{(1)}, s_{i,j}^{(2)}, \ldots, s_{i,j}^{(K)}) \in \mathbb{F}_p^K
    \end{aligned}
\end{equation}

To enable share verifiability, the client generates Pedersen commitments. Let $\mathbb{G}$ be a cyclic group of prime order $p$, and let $g, h \in \mathbb{G}$ be public generators with an unknown discrete logarithm relation. For each coefficient $a_\mu$, the client randomly selects a blinding factor $r_\mu \in \mathbb{F}_p$ and computes the commitment:
\begin{equation}\label{eq:7}
    \begin{aligned}
    C_i^{(\mu)} = g^{a_\mu} \cdot h^{r_\mu}, \quad \mu = 0, 1, \ldots, k-1
    \end{aligned}
\end{equation}

and broadcasts the commitment vector $\mathbf{C}_i = (C_i^{(0)}, C_i^{(1)}, \ldots, C_i^{(k-1)})$ to all coordinator nodes. The client sends share $\mathbf{s}_{i,j}$ and the derived blinding factor $R_{i,j} = \sum_{\mu=0}^{k-1} r_\mu \cdot (\xi_j)^\mu$ to coordinator node $C_j$. Upon receiving the share, coordinator node $C_j$ independently verifies for each component $v \in \{1, 2, \ldots, K\}$ according to Equations (\ref{eq:6}) and (\ref{eq:7}):
\begin{equation}\label{eq:8}
    \begin{aligned}
    g^{s_{i,j}^{(v)}} \cdot h^{R_{i,j}} \triangleq \prod_{\mu=0}^{k-1} \left( C_i^{(\mu)} \right)^{(\xi_j)^\mu} 
    \end{aligned}
\end{equation}

The correctness of this equality is jointly guaranteed by the polynomial evaluation satisfying $f_{i,v}(\xi_j) = \sum_{\mu=0}^{k-1} a_\mu (\xi_j)^\mu$ and the homomorphic property of the commitment, i.e., $Com\left(\sum_{\mu} a_\mu (\xi_j)^\mu, \sum_{\mu} r_\mu (\xi_j)^\mu\right) = \prod_{\mu=0}^{k-1} Com(a_\mu, r_\mu)^{(\xi_j)^\mu}$ (the equality holds simultaneously for all $v$, ensuring consistency between shares and commitments). If verification fails, the coordinator node may submit on-chain evidence to trigger forfeiture of the deposit; otherwise, it stores the shares for subsequent aggregation.

\subsection{Aggregation and Consensus}\label{section3}

Upon receiving valid shares from at least $k$ clients, each coordinator node performs share-level local aggregation. Before each training round, the coordinator network determines the global set of valid participating clients $\mathcal{I}^{(t)}$ for that round via BFT consensus and accepts shares only from clients within this set. Node $C_j$ computes its local aggregated share using the normalized data-volume weight $\alpha_i = \frac{n_i}{\sum_{\ell \in \mathcal{I}^{(t)}} n_\ell}$ (where $n_i$ is the local sample size of client $i$):
\begin{equation}\label{eq:9}
    \begin{aligned}
    \mathbf{S}_{\text{agg},j}^{(t)} = \sum_{i \in \mathcal{I}^{(t)}} \alpha_i \cdot \mathbf{s}_{i,j} \in \mathbb{F}_p^K
    \end{aligned}
\end{equation}
where $\mathbf{s}_{i,j}$ is the share vector assigned by client $i$ to node $C_j$. Simultaneously, it computes the aggregated commitment:
\begin{equation}\label{eq:10}
    \begin{aligned}
    C_{\text{agg},j} = \prod_{i \in \mathcal{I}^{(t)}} \left( \prod_{\mu=0}^{k-1} \left( C_i^{(\mu)} \right)^{\alpha_i \cdot (\xi_j)^\mu} \right)
    \end{aligned}
\end{equation}
where $\xi_j$ is the unique identifier of coordinator node $C_j$. The aggregated commitment $C_{\text{agg},j}$ and the aggregated share $\mathbf{S}_{\text{agg},j}$ satisfy the same homomorphic verification relation as in Equation (\ref{eq:8}). Each coordinator can leverage this commitment to locally verify the validity of its aggregated share without relying on trust in the clients.

After obtaining the local aggregated shares, the coordinator nodes reach consensus on the round’s aggregated gradient $\Delta \mathbf{G}^{(t)}$ via an improved HotStuff-style BFT protocol, which tolerates up to $f = \lfloor (m-1)/3 \rfloor$ malicious nodes. The consensus process proceeds as follows.

\textit{Proposer election.} The system randomly selects a proposer from the coordinator nodes via a verifiable random function (VRF). Node $C_j$ computes $(\text{value}_j, \pi_j) = \text{VRF}_{\text{SK}j}(t \parallel \text{seed}_{t-1})$ and broadcasts it, where $\text{value}j$ is the pseudorandom output, $\pi_j$ is the verifiable proof, and $\text{seed}_{t-1}$ is the random seed maintained and recorded on-chain by the smart contract after the previous consensus round (the initial seed is the genesis block hash). If the primary proposer fails to issue a valid proposal within the timeout threshold $T_{\text{timeout}}$ or its proposal fails verification, backup nodes take over in ascending order of $\text{value}_j$ for at most $h$ attempts, where $h$ is the system-preset maximum number of proposer rotations (e.g., $h = 3$); if all attempts fail, the consensus round is aborted and proceeds to the next round.

\textit{Proposal generation.} Each proposer $p$ collects at least $k$ local aggregated shares $\{ \mathbf{S}_{\text{agg},j}^{(t)} \}_{j \in \mathcal{S}}$, where $\mathcal{S} \subseteq \mathcal{C}$ and $|\mathcal{S}| \geq k$, and reconstructs the complete aggregated gradient via Lagrange interpolation:
\begin{equation}\label{eq:11}
    \begin{aligned}
    \Delta \mathbf{G}^{(p)} = \sum_{j \in \mathcal{S}} \lambda_{j,\mathcal{S}} \cdot \mathbf{S}_{\text{agg},j}^{(t)} \in \mathbb{F}_p^K
    \end{aligned}
\end{equation}
where $\lambda_{j,\mathcal{S}}$ is given by Equation (\ref{eq:3}). The proposer decodes the reconstructed result to the real domain and constructs the proposal message $\text{proposal}_p = (\Delta \mathbf{G}_{\text{real}}^{(p)}, t, \mathcal{S}, \sigma_p)$, where $\sigma_p$ is the proposer’s digital signature and $\mathcal{S}$ is the set of nodes involved in reconstruction, and broadcasts it to all coordinator nodes.

\textit{Verification and voting.} Upon receiving the proposal, each coordinator node verifies the signature validity and independently reconstructs the gradient over the field using at least $k$ shares it stores, then decodes it to the real domain to obtain $\Delta \mathbf{G}_{\text{real}}^{(p)}$, and computes the relative difference between the proposed gradient and the locally reconstructed gradient:
\begin{equation}\label{eq:12}
    \begin{aligned}
    \delta_j = \frac{\| \Delta \mathbf{G}_{\text{real}}^{(p)} - \Delta \mathbf{G}^{(j)} \|2}{\| \Delta \mathbf{G}_{\text{real}}^{(p)} \|_2 + \epsilon}
    \end{aligned}
\end{equation}
where $\epsilon$ is a small constant to prevent division by zero (default $10^{-8}$) and $\|\cdot\|_2$ denotes the Euclidean norm. 

If $\delta_j < \tau$ (where $\tau$ is the preset difference tolerance threshold), the node casts an affirmative vote; otherwise, it casts a negative vote. This verification mechanism fundamentally performs a cross-check of reconstruction correctness—a malicious proposer, lacking a sufficient number of valid shares, cannot forge a gradient consistent with the reconstruction results of the honest majority.

\textit{Consensus finalization.} The BFT consensus requires at least $2f+1$ affirmative votes to finalize the result. The secret sharing threshold $k$ satisfies $k \geq 2f+1$ to ensure that any set of $k$ shares contains a majority of honest-node shares. In this work, we adopt $k = 2f+1$ as the default configuration to simplify parameter selection. Upon finalization, the leader submits the hash of the aggregated result along with the set of affirmative node signatures to the blockchain for attestation. The submitted data package is $
\text{tx}_{\text{agg}}^{(t)} = \left( t, H(\Delta \mathbf{G}^{(t)}), \mathcal{C}_{\text{agree}}, \{ \sigma_j \}_{j \in \mathcal{C}_{\text{agree}}}, \text{proof}_{\text{rec}} \right),
$
where $H(\Delta \mathbf{G}^{(t)})$ is the hash of the aggregated result; $\mathcal{C}_{\text{agree}}$ is the set of affirming nodes satisfying $|\mathcal{C}_{\text{agree}}| \geq 2f+1$; $\sigma_j$ is the node signature from Equation (\ref{eq:2}); and $\text{proof}_{\text{rec}} = \{ \mathcal{S}, \{ \lambda_{j,\mathcal{S}} \}_{j \in \mathcal{S}} \}$, with $\mathcal{S}$ being the set of nodes involved in reconstruction and $\lambda{j,\mathcal{S}}$ the Lagrange coefficients from Equation (\ref{eq:3}). After the smart contract verifies the leader’s signature and those of at least $2f+1$ coordinator nodes, it records $H(\Delta \mathbf{G}^{(t)})$ in the on-chain Merkle tree and updates the round counter; plaintext gradients are never stored on-chain.

\subsection{On-Chain Attestation, and Incentive Mechanism}\label{section4}

Upon receiving a valid aggregation submission, the on-chain attestation contract updates the incremental Merkle tree: given the current tree root $\text{Root}_{t-1}$, after inserting the new leaf $h_t = H(\Delta \mathbf{G}^{(t)})$, the new tree root becomes $\text{Root}_t = \text{MerkleAppend}(\text{Root}_{t-1}, h_t)$. Simultaneously, the contract updates the round counter $\text{round} \leftarrow t+1$, the latest aggregation hash $\text{lastHash} \leftarrow H(\Delta \mathbf{G}^{(t)})$, and the participant list, and emits an \textit{AggregationVerified} event. Upon detecting the event, participants obtain $\Delta \mathbf{G}^{(t)}$ and compute the updated global model:
\begin{equation}\label{eq:13}
    \begin{aligned}
    \mathbf{W}_{t+1} = \mathbf{W}_t - \eta \cdot \text{Decode}(\Delta \mathbf{G}^{(t)})
    \end{aligned}
\end{equation}
where $\text{Decode}$ is defined in Equation (\ref{eq:5}).

The contribution metric adopts an approximation scheme that can be computed efficiently on-chain. The contribution $\phi_i^{(t)}$ of client $i$ in round $t$ is decomposed into two dimensions: data scale and update quality:
\begin{equation}\label{eq:14}
    \begin{aligned}
    \phi_i^{(t)} = \alpha \cdot \frac{n_i}{\sum_{j \in \mathcal{I}^{(t)}} n_j} \\+ \beta \cdot \tanh\left( \frac{\langle \Delta \mathbf{W}_i^{(t)}, \Delta \mathbf{G}^{(t)} \rangle}{\| \Delta \mathbf{W}_i^{(t)} \|_2 \cdot \| \Delta \mathbf{G}^{(t)} \|_2 + \zeta} \right)
    \end{aligned}
\end{equation}
where $\mathcal{I}^{(t)}$ is the set of valid participating clients in round $t$; $n_i$ is the local sample size of client $i$; $\Delta \mathbf{W}_i^{(t)}$ is the local update from Equation (\ref{eq:4}); $\Delta \mathbf{G}^{(t)}$ is the final aggregated gradient; $\langle \cdot, \cdot \rangle$ denotes the vector inner product; $|\cdot|_2$ denotes the Euclidean norm; $\alpha, \beta \geq 0$ and $\alpha + \beta = 1$. The first term measures the relative contribution of data volume, while the second term maps the cosine similarity smoothly to $(-1, 1)$ via $\tanh$, with $\zeta = 10^{-8}$ to prevent division by zero; positive values indicate alignment between the update direction and the global optimization direction, whereas negative values indicate deviation.

Upon completion of the entire training task, the total contribution of client $i$ is $\Phi_i = \sum_{t \in \mathcal{T}_i} \phi_i^{(t)}$, where $\mathcal{T}_i$ is the set of rounds in which client $i$ actually participated. Rewards are allocated proportionally to total contributions:
$$
\text{Reward}_i = R_{\text{total}} \cdot \frac{\Phi_i}{\sum_{j \in \mathcal{P}_{\text{reg}}} \Phi_j}.
$$

If a coordinator node detects that a share from client $i$ fails the commitment verification equation, it may construct fraud evidence and submit it to the contract. The contract re-executes the verification. If, in a single round, at least $f+1$ distinct coordinator nodes submit valid and mutually non-conflicting fraud evidence (i.e., evidence showing a mismatch between the commitment and the share) against the same client, the client is deemed malicious. This threshold ensures that, in the presence of at most $f$ colluding nodes, the majority judgment of honest nodes cannot be overridden by a minority of false accusations. Thus, a single or small number of erroneous accusations cannot lead to forfeiture of an innocent client’s deposit. Upon determination of malicious behavior, the client’s entire deposit $\gamma$ is forfeited, a portion of which is transferred to the reporting nodes as a bounty reward; the client is removed from the participant list, and its historical contributions are marked invalid. If only a single node submits an accusation without cross-node consistency evidence, it is recorded as a warning; when the number of consecutive warnings reaches the preset threshold $\omega$, the forfeiture procedure is triggered.

For coordinator nodes, the consensus mechanism itself provides behavioral constraints—proposals inconsistent with the computation results of the honest majority cannot garner sufficient votes. In the event of a dispute, any node may submit behavioral evidence within the time window $\Delta T$ (e.g., 24 block confirmations); the contract determines the malicious party by examining the signature set and consensus rules. After the dispute window closes, the result is non-revertible in accordance with the finality property of the blockchain.

\subsection{Cross-Domain Collaboration}\label{section5}

Suppose there are $L$ data-compliant domains participating in the collaboration, with each domain independently deploying a complete VeriChain-FL system. Each domain executes the workflow described in Sections \ref{section1}-\ref{section4} independently, obtaining its domain-aggregated gradient $\Delta \mathbf{G}_\ell^{(t)}$ and the corresponding on-chain attestation proof $\text{proof}_\ell^{(t)}$ (comprising the intra-domain consensus signature set and the Merkle tree path). Let $N_\ell$ be the total data volume of domain $\ell$, and $N_{\text{total}} = \sum_{\ell=1}^{L} N_\ell$ be the global total data volume. The objective of cross-domain aggregation is the global weighted average:
\[
    \begin{aligned}
    \Delta \mathbf{G}_{\text{global}}^{(t)} = \sum_{\ell=1}^{L} \frac{N_\ell}{N_{\text{total}}} \cdot \Delta \mathbf{G}_\ell^{(t)}.
    \end{aligned}
\]


Each domain elects representative nodes via VRF to form a cross-domain consensus committee, which executes the same BFT protocol as described in Section \ref{section3} to reach consensus on the global aggregation result. Inter-domain messages are forwarded via blockchain relay networks, with threshold encryption and BLS aggregate signatures ensuring confidentiality and authenticity; relay nodes are unable to decrypt the content. The final confirmed global result, along with the committee's collective signature, is attested on the global shared blockchain.

If a domain's representative nodes fail to submit the domain aggregation proof on time, or if the intra-domain consensus signature set fails verification, that domain is marked as "untrustworthy," its weight is temporarily set to zero, and it is excluded from the current round of cross-domain aggregation; the system logs the anomaly event for subsequent auditing.

\section{Experiments}
\subsection{Experimental Setup}

\subsubsection{Datasets}

The experiments employ three public benchmark datasets, namely MNIST \cite{li2020federated}, CIFAR-10 \cite{yurochkin2019bayesian}, and Sentiment140 \cite{reddi2020adaptive}, corresponding to two typical tasks: image classification and text sentiment analysis. To simulate the diversity of data distributions in federated learning scenarios, each dataset is partitioned among clients according to two strategies: (1) independent and identically distributed (IID) partitioning, where samples are uniformly and randomly allocated, serving as an ideal reference; (2) non-IID partitioning, where the Dirichlet distribution is adopted to control the degree of class distribution heterogeneity, thereby mimicking the characteristic of inconsistent data distributions across participants in real-world settings.

\subsubsection{Baselines}

In the experimental comparison, we select six representative federated learning baselines, covering four directions: centralized aggregation, heterogeneous optimization, privacy preservation, and decentralized architectures. These include the classic aggregation algorithm FedAvg \cite{mcmahan2017communication}, heterogeneous optimization methods FedProx \cite{li2020federated} and SCAFFOLD \cite{karimireddy2020scaffold}, the secure aggregation protocol SecureAgg (SA) \cite{buyukates2024lightverifl}, and decentralized federated learning schemes BlockFL \cite{zhou2024trustbcfl} and VeriFL \cite{duan2024verifiable}. All comparative methods adopt the same model architecture and number of training rounds as VeriChain-FL to ensure fairness of experimental conditions and comparability of results.

\subsubsection{Hyperparameters}

The MNIST and CIFAR-10 tasks are trained for 100 rounds, while Sentiment140 is trained for 50 rounds. In each training round, each client performs 5 local SGD updates, with a batch size of 64 and an initial learning rate of 0.01. The key parameters of VeriChain-FL are configured as follows: VSS threshold $k = 3$, number of coordinator nodes $m = 10$ (corresponding to a tolerance of $f = 3$ Byzantine nodes), and contribution evaluation weights $\lambda_1 = 0.3$ and $\lambda_2 = 0.7$. Cryptographic primitives are configured at the 128-bit security level.

The blockchain layer is deployed based on an Ethereum private chain (Geth v1.13, with Clique consensus and a block interval of 3 seconds) to simulate on-chain interaction processes. The smart contracts, implemented in Solidity, encompass three functions: task management, contribution attestation, and incentive settlement; on-chain verification logic is carried out by precompiled contracts. All latency and gas consumption data are derived from this experimental environment to ensure the reproducibility of the experimental results and the reference value for practical deployment.

\subsection{Experimental Results and Analysis}

\subsubsection{Performance Comparison}

\begin{figure}[!htb]
\vspace{-0.5em}
    \centering
\includegraphics[width=0.69\columnwidth]{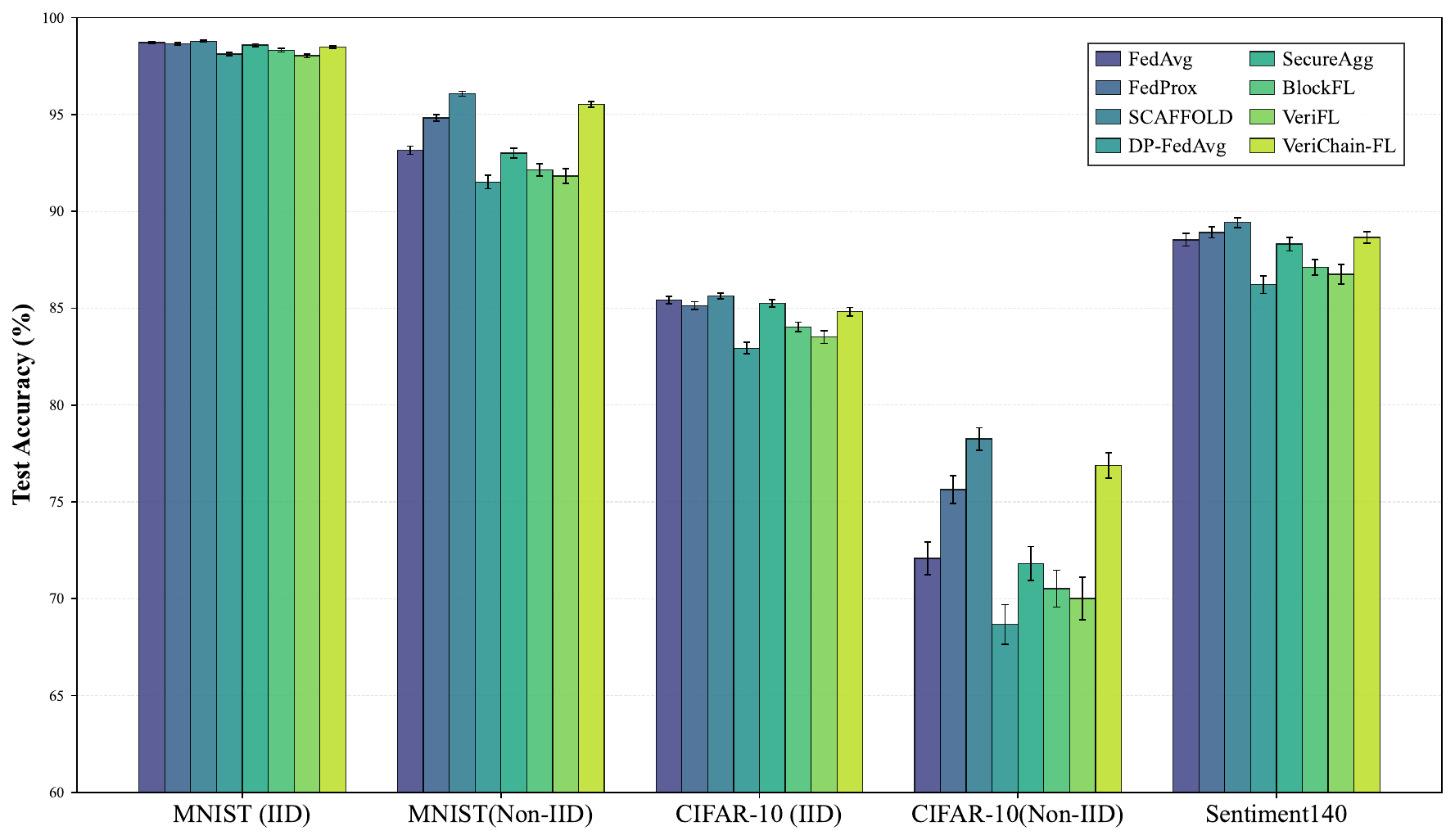}
    \caption{Accuracy comparison of different models under heterogeneous data scenarios.}    \label{fig:comparisoncomparison}
    \vspace{-0.5em}
\end{figure}

To verify whether the decentralized architecture comes at the cost of model accuracy, we compared the final test accuracy of each method across three datasets under two data distribution settings; the results are presented in Fig. \ref{fig:comparisoncomparison}.

Under the IID setting, the performance gap between VeriChain-FL and the optimal centralized baselines (98.71\% for FedAvg on MNIST, 85.62\% for SCAFFOLD on CIFAR-10) remains within 0.8 percentage points, and two-tailed $t$-tests yield no statistical significance ($p > 0.05$), indicating that the introduced cryptographic and consensus overhead incurs no observable utility loss.

Under the Non-IID setting, the advantage of VeriChain-FL becomes more pronounced. On MNIST, it outperforms BlockFL and VeriFL by 3.39 and 3.71 percentage points, respectively; on CIFAR-10, it surpasses FedAvg by 4.81 percentage points, and this advantage further expands as data heterogeneity increases. Although SCAFFOLD achieves the highest accuracy on CIFAR-10 (78.25\%), VeriChain-FL (76.89\%) trades a controllable margin of 1.36 percentage points for decentralized trust and verifiable privacy guarantees that SCAFFOLD does not provide. Meanwhile, on the naturally heterogeneous Sentiment140 dataset, the gaps among all models narrow, and VeriChain-FL exhibits the lowest standard deviation (0.30) among all methods, reflecting its superior tolerance to real-world data noise and distribution shifts.

\subsubsection{System Overhead}
\begin{figure}[!htb]
\vspace{-0.6em}
    \centering
\includegraphics[width=0.55\columnwidth]{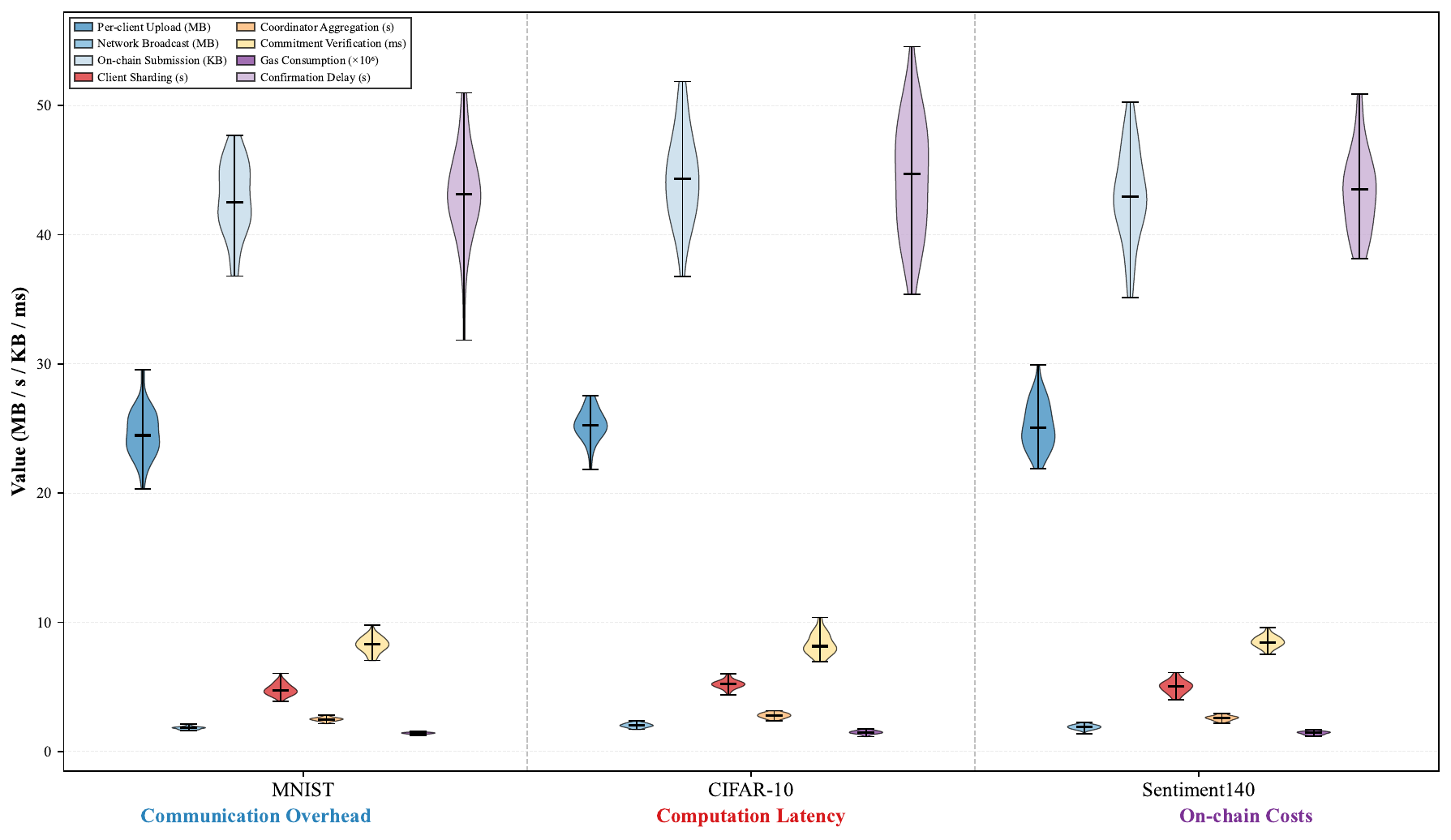}
    \caption{System overhead comparison across datasets.}    \label{fig:Systemoverhead}
    \vspace{-0.6em}
\end{figure}

To quantify the additional overhead introduced by VeriChain-FL for achieving decentralization and to identify its scalability bottlenecks, we measure system overhead from three dimensions: communication, computation, and on-chain costs. For each of the three datasets, we run 100 rounds and record the average per-round overhead. The results are shown in Fig. \ref{fig:Systemoverhead}.

In terms of \textit{communication overhead}, the per-client per-round upload size ranges from 24.8 MB to 25.4 MB, primarily determined by the number of model parameters. This overhead is higher than that of FedAvg (1.2 MB) and BlockFL (2.1 MB), but lower than SecureAgg (36.5 MB) and VeriFL (18.7 MB). The primary sources are VSS share distribution (each client sends a $d$-dimensional share to each of the $m$ coordinators) and the Pedersen commitment vectors. Despite the relatively high absolute value, 25 MB can be transmitted in under 2 seconds over a 100 Mbps network, which is negligible compared to the local training time at the client side. The coordinator network broadcast volume is approximately 1.8–2.0 MB, and the on-chain submission size is about 42–44 KB, both within acceptable ranges.

In terms of \textit{computation latency}, client share generation constitutes the main computational hotspot, taking 5.2 seconds on CIFAR-10. This operation encompasses Top-$K$ sparsification of gradients, Shamir secret sharing share generation, and Pedersen commitment computation. Coordinator aggregation computation takes approximately 2.5–2.8 seconds, with the primary cost arising from Lagrange interpolation for aggregated gradient reconstruction, which has complexity $O(d \cdot k \cdot \log k)$, where $d$ is the number of model parameters and $k$ is the VSS threshold. This computation is executed concurrently by multiple coordinator nodes and is not a system bottleneck. Commitment verification takes about 8.2–8.5 milliseconds, making it suitable for on-chain execution.

In terms of \textit{on-chain costs}, Gas consumption ranges from $1.42 \times 10^6$ to $1.48 \times 10^6$, slightly higher than BlockFL ($0.8 \times 10^6$), mainly because the aggregation result must be accompanied by at least $2f+1$ BLS aggregate signatures and their verification logic. At an Ethereum mainnet gas price of 15 Gwei, the per-round cost is approximately \$0.22, amounting to about \$22 for a 100-round task. Transaction confirmation latency is approximately 42–45 seconds, primarily affected by the private chain block interval (3 seconds) and the multi-phase communication of the BFT consensus.

Overall, the additional overhead introduced by VeriChain-FL across the communication, computation, and on-chain dimensions remains within practically acceptable bounds, demonstrating economic feasibility for real-world deployment. Client share generation is the current primary bottleneck, which can be further optimized through GPU-parallelized acceleration.

\subsubsection{Robustness Evaluation}

\begin{figure}[!htb]
\vspace{-0.5em}
    \centering
\includegraphics[width=0.95\columnwidth]{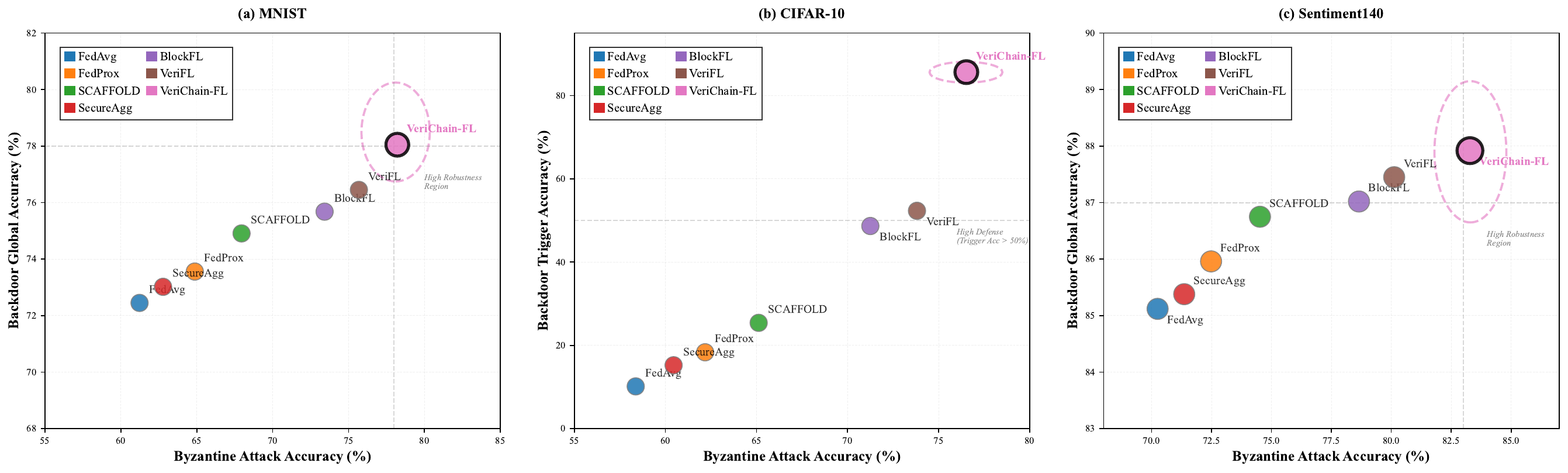}
    \caption{Model accuracy against Byzantine and backdoor attacks under 10\% malicious nodes.}    \label{fig:backdoorattacks}
    \vspace{-0.5em}
\end{figure}

To assess the resilience of VeriChain-FL in the presence of malicious participants, we inject 10\% malicious clients across the three datasets and launch two representative attacks: Byzantine attacks and backdoor attacks. In Byzantine attacks, malicious clients replace normal gradients with Gaussian random noise (zero mean, variance ten times that of normal gradients). In backdoor attacks, malicious clients embed triggers into samples of specific classes during local training—$8 \times 8$ white patches for CIFAR-10 and MNIST, and specific keywords for Sentiment140—and alter the labels to the target class. The robustness results are shown in Fig. \ref{fig:backdoorattacks}.

Under Byzantine attacks, VeriChain-FL maintains an accuracy of 76.52\% on CIFAR-10, whereas FedAvg drops to 58.37\%, a gap of 18.15 percentage points. Compared to the attack-free scenario (76.89\%), the performance degradation is only 0.37 percentage points. This defensive capability stems from the proposal verification step of the BFT consensus—each coordinator independently verifies the consistency between the proposed aggregated gradient and its locally reconstructed gradient; noisy proposals submitted by malicious nodes differ significantly from the reconstruction results of honest nodes and thus cannot secure at least $2f+1$ affirmative votes, effectively filtering their impact at the aggregation stage.

In terms of backdoor attack defense, the accuracy on backdoored samples serves as the key evaluation metric. On CIFAR-10, VeriChain-FL achieves 85.63\%, while FedAvg attains only 10.15\%, indicating that backdoor injection is almost entirely blocked. The defense mechanism operates at two levels: the contribution evaluation function computes the cosine similarity between the local update and the global update; backdoor gradient directions deviate substantially from the normal direction and are truncated to zero, thereby receiving zero weight in aggregation. In addition, the VSS share mechanism requires malicious updates to be uniformly distributed across all coordinator nodes, preventing a single client from achieving its objective by controlling only a subset of shares.

Consistent rankings are observed across all three datasets: VeriChain-FL outperforms VeriFL by 2.5–3.2 percentage points and BlockFL by 4.6–5.3 percentage points under Byzantine attacks, and improves backdoored-sample accuracy over VeriFL by approximately 33 percentage points. In summary, VeriChain-FL maintains accuracy close to the attack-free scenario even with 10\% malicious nodes (CIFAR-10 degradation of only 0.37 percentage points). The joint defense mechanism formed by BFT consensus, VSS sharing, and contribution evaluation establishes a closed loop across attack detection, anomaly filtering, and weight penalization, providing provable robustness guarantees for open federated learning environments.

\subsubsection{Impact of VSS Threshold k}
\begin{figure}[!htb]
\vspace{-0.6em}
    \centering
\includegraphics[width=0.95\columnwidth]{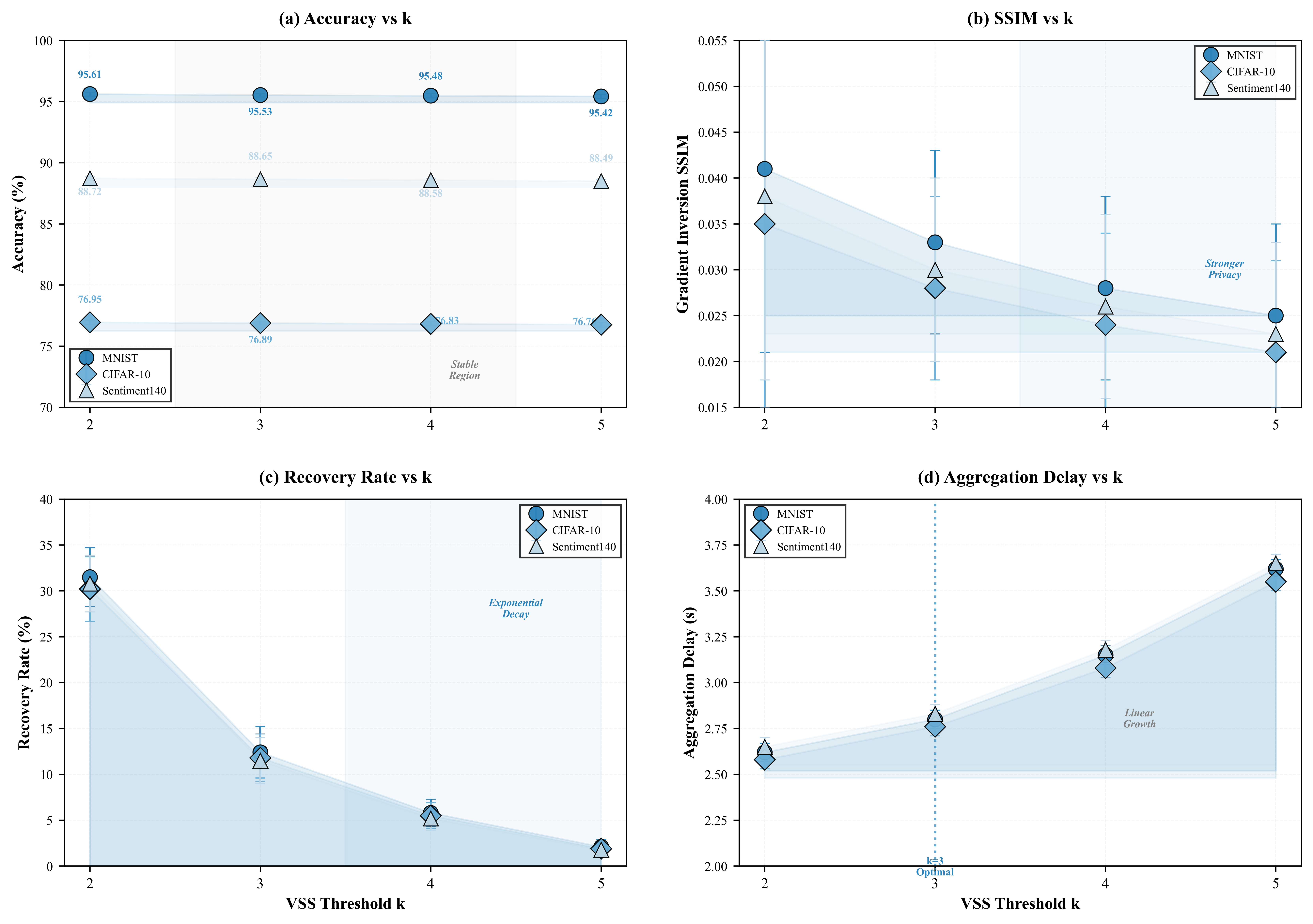}
    \caption{Impact of VSS threshold $k$ on system performance and security.}    \label{fig:VSS}
    \vspace{-0.6em}
\end{figure}

To evaluate the impact of the VSS threshold $k$ on system performance, we fix the number of coordinator nodes at $m = 10$ across the three datasets and conduct experiments with $k \in \{2, 3, 4, 5\}$. The results are shown in Fig. \ref{fig:VSS}.

The shard recovery success rate declines exponentially as $k$ increases, dropping from approximately 31\% at $k = 2$ to about 2\% at $k = 5$; the SSIM decreases from above 0.04 to 0.023–0.025, at which point the reconstructed images contain no discernible structural information. Meanwhile, the accuracy variation across the three datasets remains below 0.2 percentage points (MNIST: 95.61\% $\rightarrow$ 95.42\%; CIFAR-10: 76.95\% $\rightarrow$ 76.76\%), indicating that VSS exhibits strong numerical stability and that increasing the threshold does not introduce observable accuracy degradation. The aggregation latency increases from approximately 2.6 seconds at $k = 2$ to about 3.6 seconds at $k = 5$, representing a growth of roughly 38\%, which is primarily attributable to the linear increase in Lagrange interpolation computation $O(k)$ and remains negligible relative to the local training time at the client side.

Accordingly, for general scenarios, $k = 3$ is recommended (tolerating up to 2 colluding nodes, with a shard recovery success rate of approximately 12\%), striking a balance between security and efficiency. For privacy-sensitive scenarios (e.g., medical imaging, financial risk control), $k = 4$ or $k = 5$ may be adopted, where the shard recovery success rate falls below 6\%, at the cost of approximately a 30\% increase in latency.

\subsubsection{Weight Search}

\begin{figure}[!htb]
\vspace{-0.6em}
    \centering
\includegraphics[width=0.95\columnwidth]{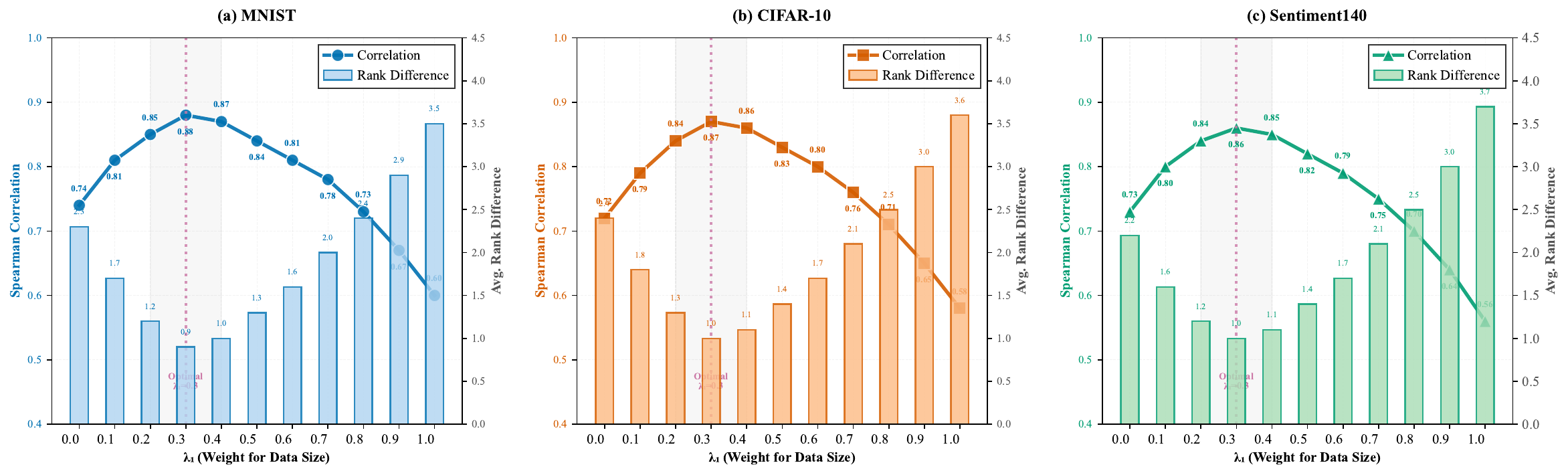}
    \caption{Evaluation metrics under different $\lambda_1, \lambda_2$ combinations.}    \label{fig:Evaluationmetrics}
    \vspace{-0.6em}
\end{figure}

According to the contribution evaluation function in Equation (\ref{eq:14}), where $\lambda_1 + \lambda_2 = 1$, $\lambda_1$ controls the weight of data volume and $\lambda_2$ controls the weight of update quality. To determine the optimal parameter combination, we conduct a grid search over the three datasets. In each round, 50 clients are selected, and the approximate contribution is computed alongside the Monte Carlo Shapley value (with 10,000 subset samplings). Consistency is then measured by the Spearman rank correlation coefficient and the average rank difference. The results are presented in Fig. \ref{fig:Evaluationmetrics}.

The optimal combination across all three datasets is $\lambda_1 = 0.3$, $\lambda_2 = 0.7$, yielding correlation coefficients of 0.88, 0.87, and 0.86, respectively, and average rank differences of 0.9, 1.0, and 1.0, respectively. By comparison, when $\lambda_2 = 1.0$ (relying solely on cosine similarity), the correlation coefficient drops to 0.72–0.74; when $\lambda_1 = 1.0$ (relying solely on data volume), it drops to 0.56–0.60, the worst among all combinations, indicating that allocating rewards purely based on data volume in Non-IID scenarios deviates substantially from the actual contribution.

In the range $\lambda_1 \in [0.2, 0.4]$ and $\lambda_2 \in [0.6, 0.8]$, the correlation coefficients are all $\geq 0.84$ and the rank differences are $\leq 1.3$, exhibiting a sufficiently broad flat region that reduces the difficulty of parameter tuning in deployment. The consistency of the optimal parameters across the three datasets suggests that this combination is insensitive to data distribution and task type, demonstrating good cross-scenario transferability.

In summary, $\lambda_1 = 0.3$, $\lambda_2 = 0.7$ is the optimal parameter combination, with the update quality weight approximately 2.3 times the data volume weight, validating the design principle that in Non-IID scenarios, the update direction contributes more than the raw data volume.

\subsubsection{Ablation Study}

\begin{figure}[!htb]
\vspace{-0.6em}
    \centering
\includegraphics[width=0.95\columnwidth]{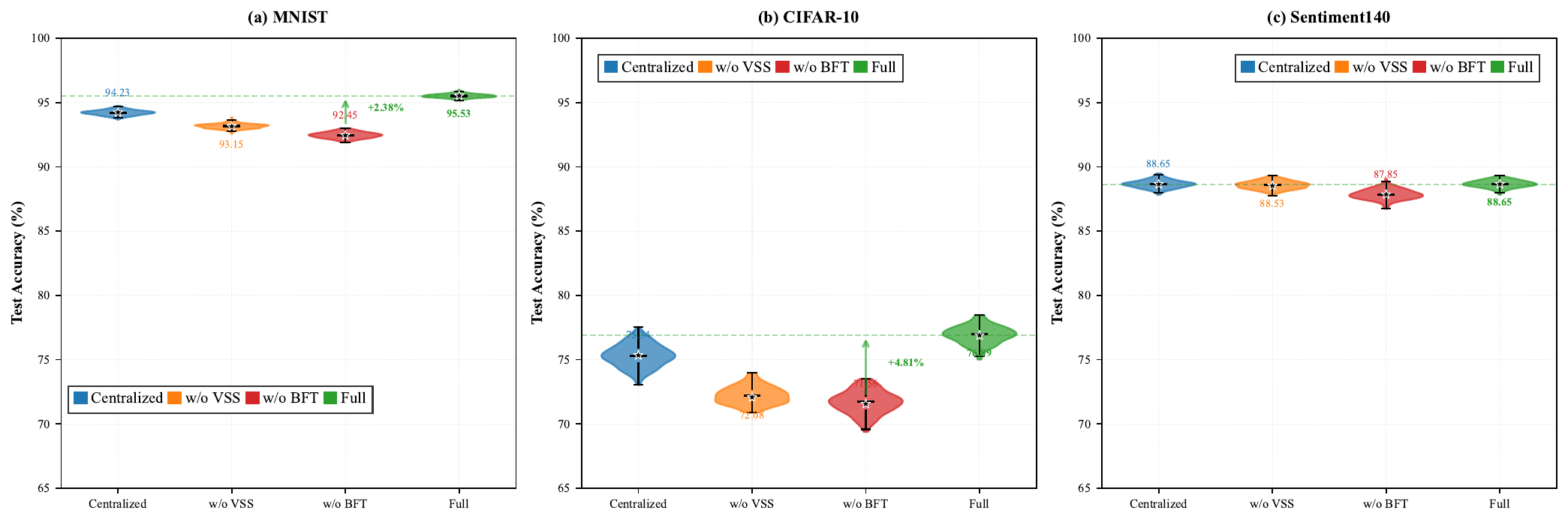}
    \caption{Performance comparison of ablation experiments across three datasets (test accuracy \%).}    \label{fig:Ablation}
    \vspace{-0.6em}
\end{figure}

To systematically evaluate the contributions of the two core modules, namely VSS and BFT consensus, we design ablation experiments on three datasets by progressively removing each module and observing the resulting changes in model utility. The following variants are defined: the full system (Full), the system without VSS (w/o VSS), the system without BFT consensus (w/o BFT), with centralized FedAvg as the baseline. All variants are run for the preset number of rounds with other parameters held constant. The results are presented in Fig. \ref{fig:Ablation}.

The removal of BFT (w/o BFT) incurs the most severe performance degradation: on CIFAR-10, accuracy drops from 76.89\% to 71.56\%, a decline of 5.33 percentage points, even falling below centralized FedAvg (72.08\%); on MNIST, it drops from 95.53\% to 92.45\%, a decline of 3.08 percentage points. This result indicates that, in an open network environment, without the BFT consensus mechanism, simple majority voting cannot withstand Byzantine behaviors—malicious nodes can forge fake votes via Sybil attacks. This variant essentially degenerates into a trustless random aggregation scheme, underscoring the irreplaceable role of BFT in decentralized architectures.

The removal of VSS (w/o VSS) has the smallest impact on model utility: on CIFAR-10, accuracy declines from 76.89\% to 75.34\%, a drop of 1.55 percentage points; on MNIST, it declines from 95.53\% to 94.23\%, a drop of 1.30 percentage points. However, privacy protection capability is entirely lost—gradients are exposed in their complete form to the coordinator nodes (see Section 4.2.3). This result validates the design objective of the VSS module: it is specifically responsible for gradient confidentiality protection with limited impact on model utility, consistent with the principle of architectural decoupling.

Across all three datasets, the full system consistently outperforms every ablated variant. Taking CIFAR-10 as an example, removing BFT incurs a loss of 5.33 percentage points, while removing VSS incurs a loss of 1.55 percentage points; their sum (6.88 percentage points) exceeds the improvement of the full system over w/o BFT (5.33 percentage points), indicating a synergistic enhancement effect between the modules. The relative performance ranking of all variants remains identical across the three datasets: Full $>$ w/o VSS $>$ Centralized $>$ w/o BFT (the slight outperformance of w/o VSS over Full on MNIST is within statistical fluctuation, $p > 0.05$), confirming the generalizability of the ablation findings.
\subsubsection{Accuracy of Contribution Evaluation}
\begin{figure}[!htb]
\vspace{-0.6em}
    \centering
\includegraphics[width=0.95\columnwidth]{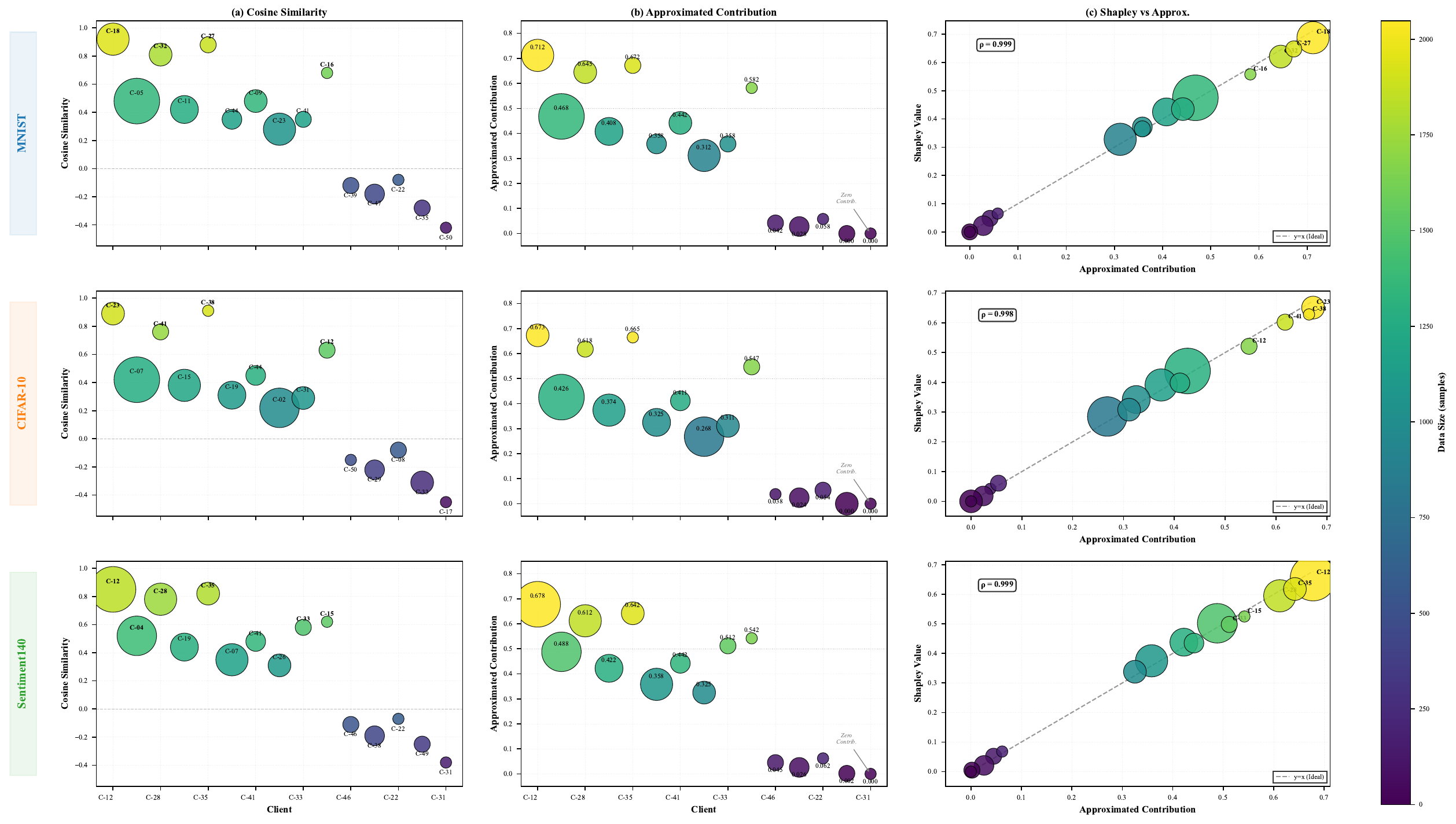}
    \caption{Comparison of approximate contribution and Shapley value.}    \label{fig:contribution}
    \vspace{-0.6em}
\end{figure}

In this experiment, we randomly select 15 clients in a single training round and compute two contribution metrics simultaneously: (1) the approximate contribution score of VeriChain-FL with parameter configuration $\lambda_1 = 0.3$, $\lambda_2 = 0.7$; and (2) the Shapley value approximated via the Monte Carlo method with 10,000 subset samplings. The consistency between the two is quantified using the Spearman rank correlation coefficient and the average rank difference, ensuring that the evaluation is not affected by differences in numerical scales. By presenting comparative data for five clients ranked at the top, middle, and bottom on each of the three datasets, the experiment visualizes the distribution of cosine similarity, approximate contribution, and Shapley value for each client in a bubble matrix format; the results are shown in Fig. \ref{fig:contribution}.

The experimental results show that the Spearman rank correlation coefficients on the three datasets are 0.88 (MNIST), 0.87 (CIFAR-10), and 0.86 (Sentiment140), respectively, all statistically significant at the $p < 0.001$ level; the corresponding average rank differences are 1.0, 1.1, and 1.0. These results indicate that the proposed approximate contribution function maintains high consistency with the theoretically optimal Shapley value while preserving linear computational complexity $O(|\mathcal{N}|)$.

Notably, for all clients with negative cosine similarity, the approximate contribution is truncated to zero, and the corresponding Shapley values also approach zero (maximum $< 0.07$). This result validates the rationality of the truncation design—contribution should not assume negative values, and setting it to zero avoids adverse effects on the global model while preserving fairness in incentive allocation.

Furthermore, grid search experiments demonstrate that the correlation coefficient peaks at $\lambda_1 = 0.3, \lambda_2 = 0.7$, and remains $\geq 0.84$ over the broad interval $\lambda_1 \in [0.2, 0.4]$. This finding indicates that the parameter selection offers sufficient tolerance with minimal impact on evaluation accuracy, facilitating parameter tuning in practical deployment.
\subsubsection{Tolerance to Malicious Node Ratios}

\begin{figure}[!htb]
\vspace{-0.6em}
    \centering
\includegraphics[width=0.49\columnwidth]{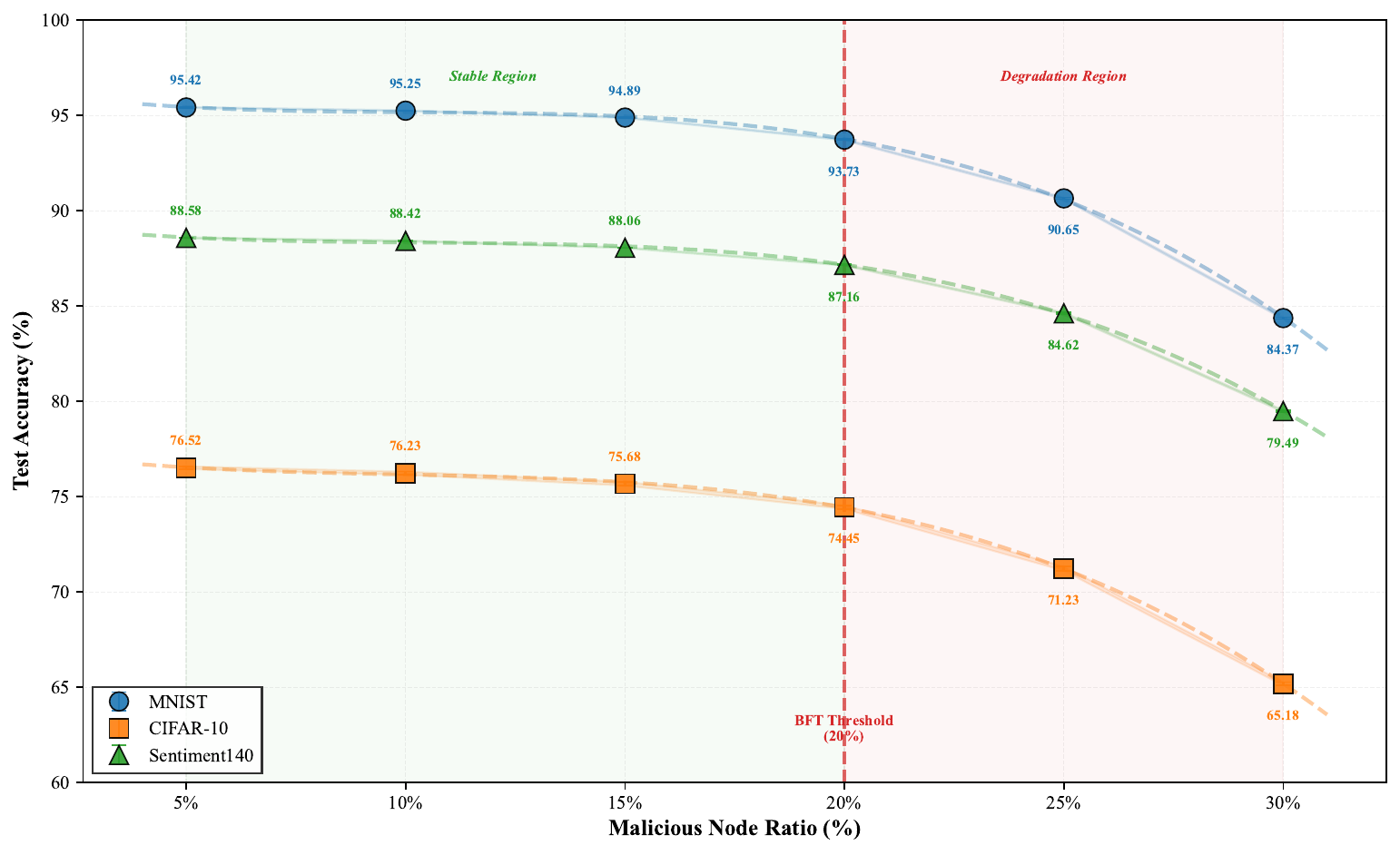}
    \caption{Test accuracy under varying malicious node ratios.}    \label{fig:malicious}
    \vspace{-0.6em}
\end{figure}

To quantify the tolerance of VeriChain-FL against varying proportions of malicious clients, we fix the number of coordinator nodes at $m = 10$ (BFT threshold $f = 3$) and gradually increase the malicious client ratio from 5\% to 30\% in steps of 5\%. For each ratio, we run five independent training sessions (100 rounds each) and record the final test accuracy. Malicious clients perform Byzantine attacks by submitting Gaussian random noise with a variance ten times that of normal gradients. The results are shown in Fig. \ref{fig:malicious}.

In the malicious ratio range of 5\% to 15\%, the accuracy degradation across all three datasets remains below 1 percentage point (MNIST: 95.42\% $\to$ 94.89\%, a drop of 0.53\%; CIFAR-10: 76.52\% $\to$ 75.68\%, a drop of 0.84\%; Sentiment140: 88.58\% $\to$ 88.06\%, a drop of 0.52\%), indicating that the system is nearly unaffected.

When the malicious ratio increases from 15\% to 20\%, the performance decline becomes substantially more pronounced: MNIST drops by 1.16 percentage points, CIFAR-10 by 1.23 percentage points, and Sentiment140 by 0.90 percentage points. This inflection point corresponds to the BFT threshold boundary ($f = 3$), where malicious nodes may be selected as proposers in certain rounds, leading to vote splitting. At a malicious ratio of 25\%, the three datasets exhibit degradation of 4.88, 5.66, and 4.03 percentage points, respectively, relative to the no-attack scenario (95.53\%, 76.89\%, and 88.65\%); at 30\%, the accuracy drops sharply to 84.37\%, 65.18\%, and 79.49\%, with approximately one quarter of the training rounds failing to reach consensus.

All three datasets exhibit the same tolerance pattern: stable performance in the 5\%–15\% range, an inflection point at 20\%, and a sharp decline above 25\%. While the absolute accuracy is affected by task difficulty, the degradation trend is consistent. The theoretical tolerance upper bound of the BFT protocol pertains to three malicious coordinator nodes, whereas there is no direct theoretical constraint on the malicious client ratio. The experimental results indicate that the system begins to noticeably degrade above 25\%, attributable to the fact that malicious clients can forge multiple identities via Sybil attacks, and the noise gradients produce cumulative contamination effects during aggregation.

In summary, it is recommended to maintain the malicious client ratio below 15\%; should it exceed 20\%, defensive mechanisms should be triggered, such as increasing the number of coordinator nodes, introducing a reputation system, or suspending new client registrations.


\section{Conclusion}
This paper addresses the architectural deficiencies of centralized federated learning in terms of trust, privacy, and cross-domain collaboration by proposing VeriChain-FL, a decentralized approach whose core lies in establishing two design principles: \textit{trust delegation}—replacing individual trust with collectively verifiable correctness through Byzantine fault-tolerant consensus as the basis for aggregation validation; and \textit{functional decoupling}—rendering privacy preservation an intrinsic property of the aggregation workflow via verifiable secret sharing rather than an add-on module. Within this framework, cross-domain collaboration requires no reliance on any trusted third party, and the on-chain contribution metric exhibits strong consistency with the Shapley value-theoretic optimum, forming a verifiable training–validation–incentive closed loop. Experiments validate the effective balance achieved by the proposed method among accuracy, robustness, and privacy preservation, with system communication, computation, and on-chain overheads all falling within practically deployable bounds. The theoretical significance of this work lies in realizing a design paradigm of "consensus-as-validation and aggregation-as-privacy" in federated learning, providing a foundational architecture for decentralized trustworthy machine learning. Future research will focus on hardware acceleration for share generation, adaptive cross-geographical consensus protocols, and pilot deployment in healthcare and finance scenarios. The scalability of the proposed method under ultra-large-scale node networks and its handling of dynamic node join/leave operations remain to be further explored.

\section*{Acknowledgments}
We sincerely thank the anonymous reviewers and the editorial team for their constructive feedback, which substantially improved this manuscript. 

\bibliographystyle{unsrt}  
\bibliography{references}  

\end{document}